\documentclass[aps, 10pt, preprintnumbers, prd, amsmath, amssymb, notitlepage, nofootinbib]{revtex4} 

\usepackage{graphicx}
\usepackage{dcolumn}
\usepackage{bbold}
\usepackage{amsmath}
\usepackage{bbm}
\usepackage{amsthm}
\usepackage{multirow}
\usepackage{enumerate}
\usepackage{amsfonts}
\usepackage{ifthen}
\usepackage{psfrag}
\usepackage{slashed}
\usepackage{hyperref}
\usepackage{gensymb}
\usepackage[utf8]{inputenc}
\usepackage{xcolor}
\usepackage{subfigure}
\usepackage{ulem}
\usepackage[utf8]{inputenc}
\usepackage{float}
\usepackage{cancel}

\newcommand{\vev}[1]{\left\langle #1 \right\rangle}

\newcommand{\be}{\begin{equation}}
\newcommand{\ee}{\end{equation}}
\newcommand{\bea}{\begin{eqnarray}}
\newcommand{\eea}{\end{eqnarray}}

\newcommand{\bra}[1]{\left<{#1}\right|}
\newcommand{\ket}[1]{\left|{#1}\right>}

\begin{document}

\title{Quantum Description of Resonant Axion-Photon Conversion in Haloscope Cavities}

\author{Yu Gao$^{1,2}$}
\email{gaoyu@ihep.ac.cn}
\author{Pirzada$^{3,2}$}
\email{pirzada@itp.ac.cn}
\author{Qiaoli Yang$^{4}$}
\email{qiaoliyang@jnu.edu.cn}

\vspace{0.5cm}
\affiliation{$^{1}$State Key Laboratory of Particle Astrophysics, Institute of High Energy Physics, Chinese Academy of Sciences, Beijing 100049, China}
\affiliation{$^{2}$School of Physical Sciences, University of Chinese Academy of Sciences (UCAS), Beijing 100049, China}
\affiliation{$^{3}$CAS Key Laboratory of Theoretical Physics, Institute of Theoretical Physics, Chinese Academy of Sciences, Beijing 100190, China}
\affiliation{$^{4}$Department of Physics and Siyuan Laboratory, Jinan University, Guangzhou 510632, China}

\begin{abstract}
{We present a study of the quantum-state dependence of resonant axion–photon conversions in haloscope cavities. 
Focusing on the low photon occupation regime, we derive the conversion rate for Fock state, coherent state and BEC state descriptions of axion dark matter. In these cases, the transition rate is proportional to the dark matter particle number and reproduces the standard haloscope power formula obtained in the classical cavity treatment. Our results provide a quantum-state formulation of the familiar cavity enhancement and show that the leading haloscope signal is insensitive to whether the local dark matter is described as a coherent wave or an incoherent particle ensemble. Therefore the standard haloscope signal is based on a fully quantum footing, which could open the possibility of using future quantum-enabled probes.
}

\end{abstract}

\maketitle

\section{Introduction}

Recently, significant interest has grown in low mass bosonic candidates for wave-like cold dark matter. Well motivated candidates include the QCD axion~\cite{Peccei:1977hh,Weinberg:1977ma,Wilczek:1977pj}, axion-like particles (ALPs)~\cite{Svrcek:2006yi}, dark photons, and light particles such as moduli (some of them overlap with ALPs)~\cite{GrillidiCortona:2015jxo,Marsh:2015xka,DiLuzio:2020wdo}. These light particles typically have a long lifetime and interact with the Standard Model particles extremely weakly, and therefore can serve as good candidates for dark matter. In particular, the classical dark matter window of axion mass is $m_a\sim 10^{-5}$ eV and with a decay constant within a few orders of magnitude around $f_a\sim 10^{13}$ GeV. The misalignment mechanism~\cite{Preskill:1982cy,Abbott:1982af,Dine:1982ah,Sikivie:1982qv} and the newly proposed mass parametric resonance~\cite{Pirzada:2026npl} naturally produce the required relic abundance in the early Universe.

The microwave frequency range of $m_a$ enables a very high precision detection method of axion-photon conversion inside a magnetized resonant cavity~\cite{Sikivie:1983ip,Graham:2015ouw,Irastorza:2018dyq}, where the conversion rate receives a characteristic enhancement by the cavity's high quality factor $Q$. 
Owing to their macroscopic de Broglie wavelengths and large occupation numbers, low-mass axion dark matter is described as a classical field. The standard haloscope conversion-power formula was established in the classical-field treatment of axion dark matter
~\cite{Sikivie:1983ip,Sikivie:1985yu}, a description that has guided four decades of successful cavity searches. 
How the familiar cavity enhancement should be understood in the single-conversion, low photon occupation regime could be useful in the quantum probe regime~\cite{Brubaker:2016ktl,Du:2018uak, Zheng:2024kxn,Wei:2025esg}. 
In a previous study~\cite{Yang:2022uil}, we examined this regime semi-classically by treating the axion field classically while quantizing the cavity electromagnetic modes, and recovered the usual Q dependent resonant response at the level of single-photon excitation. Such a formulation also provides a natural connection to photon-counting and other quantum-sensing approaches
~\cite{Backes:2020mja}. Since axions are of a quantum origin, 
it is useful to formulate the process with both the axion and cavity fields quantized and to determine explicitly how the result depends on the quantum state assigned to the dark matter. In this work, we restrict our discussion to low photon occupation cavities, where a small transition rate means that the axion conversion interval is much longer than the photon's time duration to exit the cavity, so that the cavity mostly sits on its zero excitation mode.  

For dark matter, its exact microscopic quantum state in the local vicinity is not known a priori. Depending on the degree of phase coherence and coarse graining, the local density may be modeled in various ways, ranging from incoherent particle-number states to coherent states that capture a macroscopically occupied classical-like mode. In this work we will consider both of these two limiting descriptions as controlled quantum bases for the cavity-conversion problem:
Fock states and coherent states of plane waves, and derive the axion-to-photon conversion rate. Fock states make the standard basis due to manifest quantization of particle number, and represent the lowest level of collective coherence. In contrast, coherent states are not number eigenstates, but are well-known for their classical-like behavior in the large number limit. Additionally, an excellent feature in describing dark matter can be a Bose-Einstein condensate~\cite{Sikivie:2009qn}. 
In this paper we will investigate quantum interference in the conversion process when the dark matter is in a superposed state on these bases.
We found the familiar Q dependence is encoded in the cavity final state spectral density and persists for dark matter states without a well defined global phase. This means haloscopes are sensitive to any axion dark matter with the same local density and energy dispersion, including incoherent virialized halos, Bose-Einstein condensates, or exotic non-thermal relics. 
Thus the result places the standard haloscope signal on a fully quantum footing, and opens the possibility of studying future quantum-enabled probes.

\section{On Fock Basis}

For axionic dark matter relevant to cavity resonance, its coherent scale is 10-$10^3$ meters, so each coherent patch can still be considered as a point particle in the galactic halo, and they virialize. The local axionic dark matter should contain an ensemble of such patches with various momenta. It suffices in our discussion to assume a Maxwellian-like distribution $f_{\rm DM}(\vec{k})$, and admittedly many corrections can apply considering nearby gravitational sources. Fock states are the natural basis for an incoherent virialized halo: they keep the particle-number interpretation manifest, while the relative phases of different halo patches are effectively randomized and do not contribute coherently to the cavity signal.

In the laboratory, a resonant cavity is $10^{-4}-10^{-3}$ the size of the dark matter coherent scale $\lambda_c= |\beta_a m_a|^{-1}$, so the dark matter can be considered as a number of plane waves, each modeled as an $N_i$ state with a wavevector $\Vec{k}_i=m_a \vec{\beta}$. The dark matter density matrix on the Fock state basis is
\be 
\rho \equiv \sum_i c_{ii} \ket{N_i,\vec{k}_i}\bra{N_i,\vec{k}_i}
\label{eq:decoherent_halo}
\ee
where we have dropped off-diagonal elements as patches with different velocities would naturally separate and adopt randomized phases during their long-time motion inside the virialized halo. 
The dark matter momentum distribution $f_{\rm DM}$ is occupation-weighted, with $N_{\rm DM}\equiv\sum_i c_{ii}N_i$ and $N_{\rm DM}f_{\rm DM}(\vec k)\equiv\sum_i c_{ii}N_i(2\pi)^3\delta^3(\vec k-\vec k_i)$.
The particle number $N$ in each state is in the usual sense and the state orthonormality conditions are
\be
\ket{k}=a^\dagger_k\ket{0},~~\hspace{0.1cm} 
\vev{k|k'}= (2\pi)^3\delta^3(\vec{k}-\vec{k}')
{\rm\ \  and\ }
\int \frac{{\rm d}^3 \vec{k}}{(2\pi)^3}~\ket{\vec{k}}\bra{\vec{k}}=\mathbb{1}. \label{eq:lorentz_invariant_insertion}
\ee
where we take a nonrelativistic formulation for local dark matter, and the cavity is fixed.
The only known quantity about local dark matter is its average density, which is proportional to the number of nonrelativistic axions, so that $c_{ii}$ is given by the diagonal momentum-space occupation of the local dark matter, or equivalently $N_{\rm DM}f_{\rm DM}(\vec{k}_i)$ with $\int \frac{{\rm d}^3\vec{k}}{(2\pi)^3}f_{\rm DM}(\vec{k})=1$, and the trace denotes the overall normalization. The total transition rate is the sum of contributions from each $k_i$ mode's transition rate of the process $\ket{N_{i,\rm DM}}\ket{0_{\rm cav}} \rightarrow \ket{(N_i-1)_{\rm DM}}\ket{1_{\rm cav}}$ by the axionic $g_{a\gamma}a\vec{E}\cdot\vec{B}$ interaction term. Note this dark matter $N$ is defined on an extended space and we will come back to discuss it later. For a magnetized cavity, $\vec{B}$ is an applied external static field, $\vec{B}=\vec{B}_0$, and $\vec{E}$ denotes unity-normalized quantized cavity modes, which we take the continuum around one cavity eigenmode peak:
\be 
\hat{\vec{E}}(\vec{x},t) =\sum_{\lambda_c} 
\int \frac{{\rm d} \omega_c}{2\pi}
\left(\vec{{\cal E}}_{\omega_c,\lambda_c}(\vec{x})\hat{a}_{\omega_c,\lambda_c}e^{-i\omega_c t}+
\vec{{\cal E}}^*_{\omega_c,\lambda_c}(\vec{x})\hat{a}^\dagger_{\omega_c,\lambda_c}e^{i\omega_c t}
\right),~\ \ \int_{V_c}{\rm d}^3\vec x\,|\vec {\cal E}_{\omega_c,\lambda_c}(\vec x)|^2=1,
\label{eq:E_field_quantization}
\ee
where $\lambda_c$ denotes any degenerate polarization indexes of the cavity's electric field mode, and can be dropped if only one polarization state exists. The continuum's spatial functions are mostly identical in the vicinity of a sharp peak, so we take ${\cal E}_{\omega_c}(x)\approx {\cal E}_{\omega_{\rm peak}}(x)$. 
These modes differ in energy, and they constitute the resonance width, as the resonant mode is metastable due to physical dissipative final states of the cavity and its coupled readout system. 
Writing such a `cavity' mode for the coupled system is an approximation;
Hermiticity of the complete system's Hamiltonian will guarantee the orthogonality between different $\omega_c$ modes even if they are close in energy, namely $\vev{\omega_c|\omega_c'}\propto\delta(\omega_c-\omega'_c)$.
The continuum forms a packet mode around the central peak,
\be
\ket{{\rm cav}}=\sum_{\lambda_c}\int \frac{{\rm d}\omega_c}{2\pi}\,\psi_{\lambda_c}(\omega_c)\ket{\omega_c,\lambda_c},
\qquad
\vev{\omega_c,\lambda_c|\omega'_c,\lambda'_c}=2\pi\delta(\omega_c-\omega'_c)\delta_{\lambda_c\lambda'_c},
\label{eq:cavity_wavefunc}
\ee
with unity normalization condition
\be
\vev{{\rm cav}|{\rm cav}}=
\sum_{\lambda_c,\lambda'_c}\int \frac{{\rm d}\omega_c~{\rm d}\omega'_c}{2\pi} \psi^*_{\lambda_c'}(\omega_c')\psi_{\lambda_c}(\omega_c) ~\delta(\omega_c-\omega'_c)~\delta_{\lambda_c,\lambda'_c}=
\sum_{\lambda_c}\int \frac{{\rm d}\omega_c}{2\pi}\,|\psi_{\lambda_c}(\omega_c)|^2
\equiv \sum_{\lambda_c}\int {\rm d}\omega_c\,f_{\rm cav}(\omega_c,\lambda_c),
\ee
with the cavity's normalized spectral density $f_{\rm cav}(\omega_c,\lambda_c)=|\psi_{\lambda_c}(\omega_c)|^2/2\pi$. 
This identifies with the resonance line shape, and this assumes the cavity's distinct eigenmodes are distant so the overlap between peaks is insignificant. A typical peak is generated by the decay of the metastable cavity mode. Parameterizing the amplitude decay rate by the half-width $\gamma_c=\Gamma/2$, the time integral of the decaying cavity state can use the Lorentzian spectral amplitude
\be
\psi(\omega_c)=\sqrt{2\gamma_c}\int_0^{\infty}{\rm d}t\,e^{i(\omega_c-\omega_{\rm cav,0})t-\gamma_c t}
=\frac{\sqrt{2\gamma_c}}{\gamma_c-i(\omega_c-\omega_{\rm cav,0})},
\label{eq:decay_spectral_amplitude}
\ee
\be
{\rm so ~that~}\ \ \frac{1}{2\pi}
|\psi(\omega_c)|^2=f_{\rm cav}=\frac{1}{\pi}\frac{\gamma_c}{\gamma_c^2+(\omega_c-\omega_{\rm cav,0})^2},
\ee
centered at $\omega_{\rm cav, 0}$ and the peak width contains the usual quality factor $Q\equiv 2\omega_{\rm cav,0}/\gamma_c$.
For consistency with Eq.~\ref{eq:E_field_quantization}, we use  nonrelativistic quantization of the axion field, $\hat{a}(\vec{x},t)=\int {\rm d}^3 \vec{k}/(2\pi)^{3}\left(\hat{a}_ke^{i\vec{k}\cdot\vec{x}-i\omega t}+ \hat{a}^\dagger_k e^{-i\vec{k}\cdot\vec{x}+i\omega t}\right)$, and the incoming dark matter can be interpreted as a sharp wave packet in momentum space.
For each dark matter patch, its amplitude for the transition process of exciting one photon is given formally by 
\bea 
|{\rm Amp}|^2 &=&
\left[ g_{a\gamma}
\int_{V_c}{\rm d}^3 \vec{x}{\rm d}t 
~\bra{\rm cav}\bra{k}
\int \frac{{\rm d}^3 \vec{k}}{(2\pi)^3} 
\sum_{\lambda_c}\int \frac{{\rm d}\omega_c}{2\pi}\vec{\cal E}_{\omega_c,\lambda_c}^*\cdot \vec{B}_0 
~e^{-i[(\omega_k -\omega_{c}) t-\vec{k}\cdot\vec{x}]}
\sqrt{N_i}
\int \frac{{\rm d}^3 \vec{q}~}{(2\pi)^3}\psi(q)
\ket{q}\ket{0_{\rm cav}}
\right] \label{eq:ampSq_canonical} \\
&\cdot & \left[ g_{a\gamma}^*
\int_{V_c} {\rm d}^3\vec{x}' {\rm d}t'
\bra{q'}\bra{0_{\rm cav}}
\int \frac{{\rm d}^3 \vec{k}'}{(2\pi)^3} 
\sum_{\lambda'_c}
\int \frac{{\rm d}\omega'_c}{2\pi}
\vec{\cal E}_{k'_c,\lambda'_c} \cdot \vec{B}_0~ 
e^{i[(\omega_{k'} -\omega_c') t'-\vec{k}'\cdot\vec{x}']}~ \int \frac{{\rm d}^3\vec{q}'}{(2\pi)^3}
\psi^*(q')
\sqrt{N_i} \ket{k'}
\ket{\rm cav}
\right]
\nonumber
\eea
where $\vec{k},\vec{q}$ denote the dummy momenta in expanding the axion field operator and the incoming dark matter state, respectively, and $\ket{k}$ and $\ket{q}$ denote Fock $N_i-1$ states after being acted on by the annihilation operator. The cavity 1-state $\ket{\rm cav}$ assumes the continuum expansion in Eq.~\ref{eq:cavity_wavefunc} with its own dummy variables.
After the time integral imposes energy conservation and the $\omega_c,\omega_c'$ integration is performed, its kernel reduces to the physical spectral density $f_{\rm cav}(\omega_c,\lambda_c)$.
Integrating the transition probability over the continuum, using $\lim_{T\rightarrow\infty}(2T)^{-1}\left|\int_{-T}^{T}{\rm d}t\,e^{i\Delta\omega t}\right|^2=2\pi\delta(\Delta\omega)$, gives
\be
\sum_{\lambda_c}\int\frac{{\rm d}\omega_c}{2\pi}\,|\psi_{\lambda_c}(\omega_c)|^2\,2\pi\delta[\omega(k)-\omega_c]=2\pi\sum_{\lambda_c}f_{\rm cav}(\omega(k),\lambda_c).
\ee
For dark matter, the spectral density matching is done similarly.
The amplitude and conjugate each will contribute a double-integral over $\vec{k},\vec{q}$ and $\vec{k}',\vec{q}'$.
Singling out the $\vec{q},\vec{q}'$ part of the integrand, we have
\be 
\bra{k}\left\{\int \frac{{\rm d}^3 \vec{q}}{(2\pi)^3}{\psi(q)}
\ket{q}
\int \frac{{\rm d}\vec{q}'^{3}}{(2\pi)^3}
\bra{q'} \psi^*(q')\right\}\ket{k'}=\psi(\vec{k})\psi^*(\vec{k}'),
\label{eq:rho_in_state}
\ee
for which we make use of the plane wave momentum-space density matrix,
\be 
\hat\rho_{\rm DM}\equiv\int\frac{{\rm d}^3\vec k}{(2\pi)^3}f_{\rm DM}(\vec k)\ket{\vec k}\bra{\vec k},\qquad
\bra{k}\hat\rho_{\rm DM}\ket{k'}=(2\pi)^3\delta^3(\vec k-\vec k')f_{\rm DM}(\vec k),\label{eq:wave_packet_diagonal_orthogonality}
\ee
where $f_{\rm DM}$ is normalized to unity. Note $N$ is a large dark matter particle number over its extended spatial support. This can be made explicit by replacing the continuum $\int {\rm d}^3\vec{k}/(2\pi)^3$ with a box normalization sum ${(\sqrt{V})^{-1}}\sum_k$, and  $N/V$ is the average number density that matches the physical $\rho_{\rm DM}/m_a$.
For each $\vec{k}$ mode, it matches the momentum-resolved number density $n_a(\vec q)=\bar n_a f_{\rm DM}(\vec q)$.
The density matrix takes a diagonal form due to long-time decoherence of the virialized halo, as is assumed in Eq.~\ref{eq:decoherent_halo}. 
For a DM patch, the transition probability is then obtained by inserting this diagonal density matrix together with the cavity spectral density. 
The total transition rate is obtained by summing up all the patches,
\be 
\vev{\frac{{\rm d}N}{{\rm d} t}} = \bar{n}_{\rm DM} \cdot|g_{a\gamma}|^2\int {\rm d}^3 \vec{k}~ f_{\rm DM}(\vec{k})\sum_{k_F,\lambda_F}
f_{\rm cav}(k_F,\lambda_F) 
\cdot 2\pi \delta\left[\omega(k)-\omega_c(k_F)\right]\left|{\cal F}_{\vec{k},\lambda_F}\right|^2.
\label{eq:rate_canonical_with_delta}
\ee
where we introduced an average $\vev{~}$ over an unknown global relative phase $\phi_0$ between the eigenfunction wave-front and the cavity's spatial location. Ignoring the small variation of the dark matter wavefunction inside the cavity, the relevant overlap is
\be
\mathcal F_{\vec{k},\lambda_F}\equiv \int_{\rm V_c}{\rm d}^3 \vec{x}\,e^{i\vec{k}\cdot\vec{x}}\,\vec{\cal E}_{k_F,\lambda_F}(\vec x)\cdot \vec{B}_0(\vec x).
\ee
In the quantum-amplitude treatment one simply obtains $|\mathcal F_{\vec{k},\lambda_F}|^2$. Technically speaking, if instead one writes the incoming axion patch as a real classical field with an unknown phase $\phi_0$ and average over that phase from patch to patch, then
\be 
\left\langle \left(\mathrm{Re}\left[e^{-i\phi_0}\mathcal F_{\vec{k},\lambda_F}\right]\right)^2\right\rangle_{\phi_0}=\frac{1}{2}\left|\mathcal F_{\vec{k},\lambda_F}\right|^2,
\ee
for a uniform phase $\phi_0$ average. Thus the factor $1/2$ used here arises from averaging the square of the real, depending on the randomness in $\phi_0$. Yet it is absorbed back into the classical wave amplitude-square when matching the dark matter density, does not affect the final rate, and leaves the classical rate insensitive to the phase randomness among classical components. This average is not inserted into the quantum calculation, which contains $|\mathcal F_{\vec k,\lambda_F}|^2$ directly.
In the continuous limit,
\be 
\vev{\frac{{\rm d}N}{{\rm d} t}} = \bar{n}_{\rm DM} \cdot|g_{a\gamma}|^2\int {\rm d}^3 \vec{k}~ f_{\rm DM}(\vec{k})\sum_{\lambda_F}
2\pi f_{\rm cav}(\omega(k),\lambda_F)
\left|{\cal F}_{\vec{k},\lambda_F}\right|^2
\label{eq:rate_canonical}.
\ee
The quality factor enhancement emerges from the convolution of dark matter and cavity mode distributions.
For the cavity we use a Lorentzian lineshape with $Q$\footnote{In practice, this cavity quality factor is replaced by the loaded quality factor of the cavity-readout system, which can be further scrutinized by spectral significance extraction~\cite{Whitening}.},
\be
2\pi f_{\rm cav}(\omega)=\frac{4Q}{\omega_{\rm cav,0}}\,\frac{1}{1+4Q^2\left(\frac{\omega-\omega_{\rm cav,0}}{\omega_{\rm cav,0}}\right)^2},\qquad 2\pi f_{\rm cav}(\omega_{\rm cav,0})=\frac{4Q}{\omega_{\rm cav,0}}.
\label{eq:lorentzian_Q_explicit}
\ee
and for dark matter we use a relative-velocity-shifted Maxwellian distribution $f^{\rm lab}_{\rm DM}$. Their convolution yields 
\begin{equation}
Q_{\rm eff}\equiv\frac{\pi m_a}{2}\int {\rm d}\omega\,f_{\rm DM}^{\rm lab}(\omega)f_{\rm cav}(\omega),\qquad
\label{eq:main_finite_linewidth_power}
\end{equation}
and we refer to Appendix~\ref{app:maxwell_qeff} for calculation details. Note using a Maxwellian dark matter distribution generally yields a fractional difference from that of a Lorentzian dark matter distribution, and a smaller $Q_{\rm eff}$. See Appendix's Fig.~\ref{fig:app_shm_optimized} for some optimization. With the dark matter's $Q_{\rm DM}\sim 2/v_{\rm DM}^2$, the $Q_{\rm eff}$ obtained from a matched Maxwellian distribution is about 1/3 {\it lower} than that from a Lorentzian distribution. The cavity's excitation power output is therefore
\be 
P_{\rm cav}=m_a\vev{\frac{{\rm d} N}{{\rm d }t}}=Q_{\rm eff}~g_{a\gamma}^2\frac{\rho_{\rm DM}}{m_a}B_0^2V_c\cdot\frac{\left|{\cal F}\right|^2}{B_0^2 V_c} \,.
\ee
where ${\cal F}$ is evaluated at the peak mode and $|{\cal F}|^2/(B_0^2 V_c)\rightarrow C$ identifies with the cavity's geometric form factor. This formula agrees with a classical field calculation, and it is understood this quantity can fluctuate over time intervals longer than the DM coherent time $t>t_c=Q\cdot 2\pi/m_a$. For dark matter on number-states, this fluctuation in $\sigma(N_{\rm DM})\sim 1/\sqrt{N_{\rm DM}}$ is classical since $N_i$ are eigenvalues and do not contribute quantum fluctuation to particle number, i.e. $\sigma(N_i)=0$.

\section{On Coherent State Basis}
\label{sect:coherent}

While $N$-states give a clean description of the single axion conversion process, they are oblivious of the wavefunction phase, and do not possess a collectively coherent component. It is also common to model the local dark matter, at least partially, as a coherent plane wave that behaves classically, as the large $N$ limit of the quantum system. In such a scenario, the good choice is using the coherent state $\alpha$ for a plane wave mode, and its field value satisfies
\bea 
\vev{\alpha,k_0|\hat{a}(x)|\alpha,k_0} &=& \bra{\alpha,k_0}\int \frac{{\rm d}^3\vec{k}}{{(2\pi)^3 }}  \left(\hat{a}_{{k}} e^{i\vec{k} \cdot \vec{x}-i\omega t}+\hat{a}_{k}^\dagger e^{-i\vec{k} \cdot \vec{x}+i\omega t} \right)
\ket{\alpha,k_0}  \\
&=&\int \frac{{\rm d}^3\vec{k}}{{(2\pi)^3 }}{2\rm Re}\left(\alpha~e^{i\vec{k} \cdot \vec{x}-i\omega t} \right) \cdot (2\pi)^3\delta^3(\vec{k}-\vec{k}_0)
=2|\alpha|\cos [\vec{k}_0 \cdot \vec{x}-\omega(k_0) t +{\rm Arg}(\alpha)] \nonumber
\eea 
where the $\alpha$ magnitude square $|\alpha|^2$ also equals the vev of particle number, and the phase Arg$(\alpha)$ gives a collective phase that the state evolves in coherence. 
Here $\hat{a}_k$ is the canonical plane-wave annihilation operator, and the coherent state is defined in the usual way,
\be
\ket{\alpha,{k}}=e^{-|\alpha|^2/2}\sum\frac{\alpha^n}{\sqrt{n!}}\ket{n,{k}}   ~{\rm for~ each~{k}};~~
\hat{a}_k\ket{\alpha,{k}}=\alpha \ket{\alpha,{k}}.
\ee
Similar to the previous section, we also consider dark matter as a large number of small patches that make up the local halo density. The difference is that each patch is now modeled by an internally coherent state, while different patches assume randomized and distinct phases. At this point, we emphasize that coherent states are used as a theoretical tool to study extremely coherent patches. We do not propose a specific halo modeling (see Ref.~\cite{Edwards:2018ccc,Yavetz:2021pbc} and~\cite{Cheong:2024ose,Bao:2025nsd} for some recent attempts) with coherent states here, which will face some caveats. In particular, since internal interaction is required to maintain coherence, it needs to be part of a larger system. We will make some comparison with the DM Bose-Einstein condensate scenario in subsection~\ref{sect:BEC}.

Since the coherent state is an eigenstate of the annihilation operator, the DM field operator produces $\sim \sqrt{N_{\rm DM}}$ after acting on such a state; one will expect
\be 
\left|\vev{\alpha'_{\rm DM},1_{\rm cav}| \hat{a}(x)\hat{E}(x)|\alpha_{\rm DM},0_{\rm cav}}\cdot \vec{B}_0\right|^2 \propto {N_{\rm DM}}
\ee
for sufficiently close $\alpha, \alpha'$, and we will show this more rigorously in the following derivations. First, let us consider the incoming DM patch as a coherent state $\ket{{\rm in }}\equiv \ket{k}\ket{\alpha_{\rm I}}$, or as an expansion over their bases:
\be
\ket{\rm in}  = \int\frac{{\rm d}^3 \vec{k}}{(2\pi)^3}\frac{{\rm d^2} \alpha}{\pi} \psi({k},\alpha) \ket{\alpha, {k}}, \label{eq:in_state_expansion} ~~~{\rm where}~
~~\psi({k},\alpha) \equiv \vev{\alpha,k|{\rm in}} 
\ee
Some clarifications are necessary for the DM coherent states. In momentum space we still assume the orthonormal condition  $\vev{k|k'}=(2\pi)^3\delta^3(\vec{k}-\vec{k}')$ between DM patches, and we will take the large $|\alpha|^2$ limit whenever appropriate. The density matrix is $
\rho_{\rm in } = \sum_{\alpha,\alpha';k,k'} \psi({k},\alpha)\psi^*({k}',\alpha')\ket{\alpha,{k}}\bra{\alpha',{k}'}$, or 
\be 
\rho_{\rm in } = \ket{\rm in}\bra{\rm in}
= \int\frac{{\rm d}^3\vec k}{(2\pi)^3}\frac{{\rm d}^3\vec k'}{(2\pi)^3}
\frac{{\rm d}^2\alpha}{\pi}\frac{{\rm d}^2\alpha'}{\pi}\,
\psi(\vec k,\alpha)\psi^*(\vec k',\alpha')\ket{\alpha,\vec k}\bra{\alpha',\vec k'},
\ee
which isn't diagonal between $\alpha$ indices as coherent states are over-complete. Note the expansion in $\alpha$ space satisfies the condition 
\be 
\ket{\alpha}=\int \frac{{\rm d^2} \Delta\alpha}{\pi} \ket{\alpha+\Delta \alpha}\vev{\alpha+\Delta\alpha|\alpha}~~{\rm with}~~|\vev{\alpha+\Delta\alpha|\alpha}|^2 =e^{-|\Delta\alpha|^2}
\label{eq:in_coherent_density_matrix}
\ee
that is, $\alpha$ is equivalent to a superposed state with $\psi(\alpha',\alpha)=\vev{\alpha|\alpha'}$, which diminishes exponentially with $|\alpha'-\alpha|^2$. So for each DM patch, we only model it with {\it distinct} $\alpha_{\rm I}$ states, satisfying $e^{-|\alpha_{\rm I}-\alpha_{\rm I}'|^2}\rightarrow 0$ in the large number limit. 

Since $\ket{\vec{k}}$ is canonically quantized, for proper normalization we may still want to consider it as a sharp wave packet centered at $\vec{k}$, and $\psi(\vec{k})$ describes any internal dispersion. Formally, one may consider a general case that each $\alpha(\vec{k})$ is generated independently by a displacement operator with $\hat{a}_{\vec{k}}$:
\be 
\ket{\rm in} = \sum_{\vec{k}} e^{\alpha({\vec{k}})\hat{a}^\dagger_{\vec{k}}-\alpha^*({\vec{k}})\hat{a}_{\vec{k}}} \ket{0} = \sum_{\vec{k}} \ket{\alpha(\vec{k}),\vec{k}},
\label{eq:general_coherent_in}
\ee
and each $|\alpha(\vec{k})|^2$ should represent a number distribution $f(\vec{k})$, and $\int {\rm d}{\vec{k}}|\psi(\vec{k})|^2 |\alpha(\vec{k})|^2$ matches the packet's total number. A pure in-state may be written as 
\be 
\ket{\rm in } =  
\sum_{\vec{k}} \int\frac{{\rm d^2} \beta_k}{\pi}
\vev{\beta_k|\sqrt{f(\vec{k})}~e^{i\delta(\vec{k})}}
\ket{\beta_k,\vec{k}}, ~\text{with} ~\alpha(\vec{k}) \equiv \sqrt{f(\vec{k})}~e^{i\delta(\vec{k})},
\label{eq:coherent_in_pure}
\ee
and $\delta(k)$ denotes some undetermined continuous phase function $\delta(\vec{k})$, and $\beta_k$ is the coherent number for each independent $\vec{k}$ mode. 

However, large freedom with this general form unnecessarily extends our discussion toward various $N_{\rm DM}$ - {\it degenerate} ways to model such a density matrix, plus derivation complications with multi-layer normalizations.   
So instead we will use a sharp packet approximation as Eq.~\ref{eq:general_coherent_in} is introduced for normalization purposes. Here it suffices to assume that a single mode is predominant in the packet, and consider a simpler construct of the state:
\be 
\ket{\rm in}\approx \frac{1}{\sqrt{\sum f(\vec{k})}}\sum_{\vec{k}} \sqrt{f(k)}e^{i\theta(\vec
k)} \ket{\alpha_{\rm I},\vec{k}} = \ket{\alpha_{\rm I}}\otimes
\left(
\frac{1}{\sqrt{\sum f({\vec{k}})}}  
\sum_{\vec{k}}
\sqrt{f(k)}e^{i\theta(\vec{k})}
\ket{\vec{k}}
\right)
\label{eq:in_coheret_split}
\ee
which essentially breaks up the base $\{\ket{\alpha(\vec{k}),\vec{k}}\}\rightarrow \ket{\alpha}\otimes\{\ket{\vec{k}}\}$ by assuming a common distribution in the coherent space, and lets the momentum-space $|\psi(\vec{k})|^2$ match $f(\vec{k})$ instead. Admittedly, $e^{i\theta}\ket{\alpha}\neq \ket{\alpha e^{i\theta}}$ and this construct intrinsically differs from Eq~\ref{eq:coherent_in_pure}. The phase angle $\theta$ cannot be absorbed into phase factors on the $\{\ket{\alpha(\vec{k}),\vec{k}}\}$ base save for one exception: $\theta$ can be removed by a global shift if $\delta(\vec{k})$ is uniform. We take this limit for a sharp wave packet, and separate the wavefunction as
\be 
\psi(\vec{k},\alpha) \rightarrow \psi_k(\vec{k}) \cdot \psi_\alpha(\alpha),
\label{eq:nonentanglement}
\ee
where $\psi_k$ is given by Eq.~\ref{eq:in_coheret_split} after dropping $\theta$, and $\psi_\alpha(\alpha)=\vev{\alpha|\alpha_{\rm I}}$. This treatment is a separable wave-packet approximation; it essentially ignores phase variations off the central peak of the packet. The rationale can be justified as each dark matter packet has negligibly small internal dispersion compared to that between packets, where a sharp distribution limit applies, and we postpone a packet's internal $\ket{\alpha(\vec{q}),\vec{q}}$ modeling to further study.

\bigskip

\begin{figure}[h]
    \centering
    \includegraphics[width=0.4\linewidth]{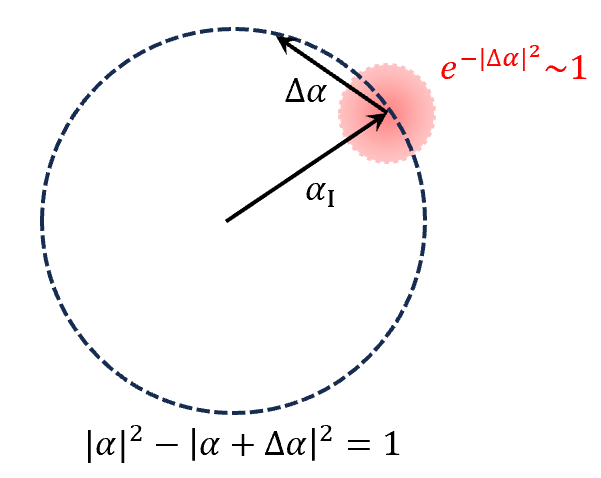}
    \caption{Coherent parameter contour for imposing $|\alpha_{\rm I}|^2 -|\alpha_{\rm I}+\Delta\alpha|^2 = 1$ (black dashed) and the significant overlap region for $|\vev{\alpha_{\rm I}+\Delta\alpha|\alpha_{\rm I}}|^2={\cal O}(1)$ (red shaded). The overlap region is exaggerated in size for illustration, as a typical radius has $|\alpha_{\rm I}|=\sqrt{N}\gg 1$.} 
    \label{fig:MinusOne_overlap}
\end{figure}

One more caveat needs to be addressed about the out state. Since dark matter axions typically have a small but nonzero mass, and a large $|\alpha|$ state has a very peaked particle number distribution at $n=|\alpha|^2$, it might be tempting to consider $|\alpha_{F}|^2=|\alpha_{I}|^2-1$ to enforce `one' axion loss in the process. However, this turns out to be incorrect as such an $\alpha_{F}$ barely overlaps with $\alpha_{I}$, as shown in Fig~\ref{fig:MinusOne_overlap}. The region of significant overlap is $e^{-|\Delta\alpha|^2}<{\cal O}(1)$, while the $\Delta\vev{N}=-1$ trajectory is an extended circle of radius $\sqrt{N}$. Their common region only contains a tiny $\Delta\vev{N}=-1$ section of arc, while the overlap region can reach a larger change in the particle number:
\be
\Delta \vev{N} = |\alpha_{I} +\Delta \alpha|^2 - |\alpha_{I}|^2 
=2|\alpha_{I}||\Delta\alpha|\cos{\left({\rm Arg}\alpha_I- {\rm Arg}\Delta\alpha \right)}
 + {\cal O}(\Delta \alpha^2).
\ee
It means that one-axion subtraction does not specify a unique coherent state, and the maximum occurs when $\Delta \alpha$ aligns with $\alpha_{I}$ in the complex plane, keeping the phase unchanged. For large $N$, most states on the trajectory have very suppressed overlap with $\ket{\alpha_I}$. Since the interaction with the cavity is a small perturbation on the DM state, we expect the out state to be close to $\ket{\alpha_{\rm I}}$, and only its projection in the overlap region contributes significantly to the signal rate.
As the transition carries one cavity excitation, we can formally write the transition state with one cavity photon excitation as 
\bea 
\ket{\rm out}-\ket{\rm in}\equiv \ket{{\rm DM}, 1_{\rm cav}} &=& \int\frac{{\rm d^2} \alpha_{\rm F}}{\pi}\psi_{\rm F}\ket{\alpha_{\rm F},1_{\rm cav}},  \nonumber \\
{\rm with~the~transition~|Amp|^2} &=& \left|\bra{{\rm DM}, 1_{\rm cav}}-i\int {\bf H}{\rm d}t\ket{\alpha_{\rm I},0_{\rm cav}} \right|^2,
\label{eq:coherent_expand_trans_on_coherent}
\eea
in which $\psi_{\rm F}$ is the transition state distribution that satisfies
\be 
\psi_{\rm F}(\alpha) = \bra{\alpha,1_{\rm cav}}-i\int {\bf H}{\rm d}t\ket{\alpha_{\rm I},0_{\rm cav}} ~\propto~ \alpha_{\rm I}\vev{\alpha|\alpha_{\rm I}}e^{-ikx}{\cal A}_{\rm cav}+ \alpha^*\vev{\alpha|\alpha_{\rm I}}e^{ikx}{\cal A}_{\rm cav}^{'},
\ee
where ${\cal A}$ is a shorthand for the cavity part in the amplitude.
Note the out state is not a single coherent state, and the total amplitude-square derives from taking its norm in dark matter $\alpha$, $k$ and cavity $k_c$ spaces. The full $|{\rm Amp}|^2$ expression is
\bea
&~&~\left(\sum_{\lambda'_c}\int \frac{{\rm d}\omega'_c}{2\pi} \int\frac{{\rm d^2} \beta}{\pi}\frac{{\rm d}\vec{k}'^3}{(2\pi)^3}\right)
\left(\sum_{\lambda_c}\int \frac{{\rm d}\omega_c}{2\pi}\int\frac{{\rm d^2} \alpha}{\pi}\frac{{\rm d}^3 \vec{k}}{(2\pi)^3}\right)
\psi_{\rm F}^*(\beta,\vec{k}',\omega'_c,\lambda'_c)\psi_{\rm F}(\alpha,\vec{k},\omega_c,\lambda_c)\vev{\beta,\vec{k}',\omega'_c,\lambda'_c|\alpha,\vec{k},\omega_c,\lambda_c}
\nonumber \\
&=& 
\sum_{\lambda_c}\int \frac{{\rm d}\omega_c}{2\pi} \frac{{\rm d}^3 \vec{k}}{(2\pi)^3}\frac{{\rm d^2} \beta}{\pi}\frac{{\rm d^2} \alpha}{\pi}\psi_{\rm F}^*(\beta,\vec{k},\omega_c,\lambda_c)\psi_{\rm F}(\alpha,\vec{k},\omega_c,\lambda_c)\vev{\beta,\vec{k},\omega_c,\lambda_c|\alpha,\vec{k},\omega_c,\lambda_c}
\label{eq:amp2_full_coherent}
\eea
and $\vev{\beta,\vec{k},\omega_c,\lambda_c|\alpha,\vec{k},\omega_c,\lambda_c}=\vev{\beta|\alpha}$. We still need to determine the transition wavefunction $\psi_{\rm F}$ by 
\bea 
\psi_{\rm F}&=& \bra{\alpha,\vec{k},\omega_c,\lambda_c} {-i\int{\rm H}{\rm d}t \ket{\rm in}} \nonumber \\
&=& \bra{\alpha,\vec{k},\omega_c,\lambda_c}-ig_{a\gamma}\int {\rm d}^3 \vec{x}{\rm d} t
\int~\frac{{\rm d}^3 \vec{k}_I }{(2\pi)^3} (\hat{a}^\dagger_{k_I}e^{- i\vec{k}_I\cdot\vec{x}+i\omega_I t} + \hat{a}_{k_I}e^{i\vec{k}_I\cdot\vec{x}-i\omega_I t})
\nonumber \\
&&\cdot 
\sum_{\iota_c} \int \frac{{\rm d}q_c}{2\pi}
(\hat{a}^{\dagger}_{q_c,\iota_c}\vec{{\cal E}}^*_{q_c,\iota_c}(\vec{x})e^{i q_c t}+\hat{a}_{q_c,\iota_c}\vec{{\cal E}}_{q_c,\iota_c}(\vec{x})e^{-iq_c t})
\cdot \vec{B}(\vec{x})\cdot
\int \frac{{\rm d^2} \gamma_I}{\pi}~
\psi_{I}(\gamma_I,\vec{k}_I)\ket{\gamma_I,\vec{k}_I,0_{\rm cav}}
\eea
where we use dummy indices $q_c,\iota_c$ in the ${\cal E}$ operator to differentiate them from those in Eq.~\ref{eq:amp2_full_coherent}. Here, we consider the in state as a single coherent state $\ket{\alpha_{\rm I}}$, namely {\it choosing} $\psi_I(\gamma_I,k_I)=\vev{\gamma_I|\alpha_I}\psi(k_I)$, so that 
\be 
\int \frac{{\rm d^2} \gamma_I}{\pi}\psi_I(\gamma_I,k_I)\ket{\gamma_I}\ket{k_I} = \psi(\vec{k}_I)\ket{k_I} \int \frac{{\rm d^2} \gamma_I}{\pi}~ \ket{\gamma_I}\vev{\gamma_I|\alpha_I}= \psi(k_I)\ket{k_I}\ket{\alpha_I}
\ee
due to the completeness condition $\int {\rm d^2} \gamma_I /\pi \ket{\gamma_I}\bra{\gamma_I}={\mathbb 1}$. This choice essentially treats each {\it distinct} coherent state as an independent component of DM in the large $N$ limit, and simplifies $\psi_{\rm F}$ into
\bea 
\psi_{\rm F}&\rightarrow & \bra{\alpha,\vec{k},\omega_c,\lambda_c}-i\int{\rm H}{\rm d}t \ket{\rm in} \nonumber \\
&=& \bra{\alpha,\vec{k},\omega_c,\lambda_c}-ig_{a\gamma}\int {\rm d}^3 \vec{x}{\rm d} t
\int~\frac{{\rm d}^3 \vec{k}_I }{(2\pi)^3} (\hat{a}^\dagger_{k_I}e^{- i\vec{k}_I\cdot\vec{x}+i\omega_I t} + \hat{a}_{k_I}e^{i\vec{k}_I\cdot\vec{x}-i\omega_I t})
\nonumber \\
&&\cdot \sum_{\iota_c}
\int 
\frac{{\rm d} q_c}{2\pi} 
\left(
\hat{a}^{\dagger}_{q_c,\iota_c}\vec{{\cal E}}^*_{q_c,\iota_c}(\vec{x})e^{iq_c t}+\cancel{\hat{a}_{q_c,\iota_c}\vec{{\cal E}}_{q_c,\iota_c}(\vec{x})e^{-i q_c t}}
\right)
\cdot \vec{B}(\vec{x})~
\psi_{I}(\vec{k}_I)\ket{\alpha_I,\vec{k}_I,0_{\rm cav}}
\eea
for a single $\alpha_I$ incident DM coherent state. The cavity mode's annihilation operator can be dropped as it acts on the cavity ground state, and it also smears out the $e^{i\omega_I t}$ part of the axion field after time integration. Similarly only the $\hat{a}$ operator term in $\psi_{\rm F}$ remains as it makes a non-oscillatory combination with the cavity's creation operator term. Plugging $\psi_{\rm F}$ into Eq.~\ref{eq:amp2_full_coherent}, and exploiting the non-entanglement assumption in Eq.~\ref{eq:nonentanglement} that allows performing the coherent-space integral first, we have
\bea 
|{\rm Amp}|^2 &=& \int...~\frac{{\rm d}^3 \vec{k}}{(2\pi)^3} \frac{{\rm d}^3 \vec{k}'}{(2\pi)^3} \psi_{I}^*(k')\psi_{I}(k)\left(\int\frac{{\rm d^2} \alpha}{\pi}\frac{{\rm d^2} \alpha'}{\pi}\vev{\alpha|\hat{a}_k|\alpha_{\rm I}}
\vev{\alpha'|\hat{a}_{k'}|\alpha_{\rm I}}^*
\vev{\alpha'|\alpha}\right)~ ... \nonumber \\
&=& \int...~\frac{{\rm d}^3 \vec{k}}{(2\pi)^3} \frac{{\rm d}^3 \vec{k}'}{(2\pi)^3} \psi_{I}^*(k')\psi_{I}(k)\left(\int\frac{{\rm d^2} \alpha}{\pi}\frac{{\rm d^2} \alpha'}{\pi}
\vev{\alpha|\alpha_{\rm I}|\alpha_{\rm I}}
\vev{\alpha_{\rm I}|\alpha_{\rm I}^*|\alpha'}
\vev{\alpha'|\alpha}
\right)
~ ... \nonumber \\
&=& |\alpha_{\rm I}|^2 \cdot \int...~\frac{{\rm d}^3 \vec{k}}{(2\pi)^3} \frac{{\rm d}^3 \vec{k}'}{(2\pi)^3} \psi_{\rm I}^*(k')\psi_{\rm I}(k) ...
\eea
and the integral after the $|\alpha_{\rm I}|^2$ prefactor is identified with that in Eq.~\ref{eq:ampSq_canonical} with a replacement $\sqrt{N_i}\rightarrow 1$. The remaining momentum and cavity part of the calculation follows that with one-particle expressions in the Fock state calculation in the previous section. The average transition rate is then
\be 
\frac{{\rm d}N}{{\rm d}t} = |g_{a\gamma}|^2|\alpha_I|^2\int {\rm d}^3 \vec{k}~ f_{\rm DM}(\vec{k})\cdot \sum_{\lambda_c}
2\pi f_{\rm cav}(\omega(\vec{k}),\lambda_c)
\cdot |{\cal F}_{\omega_c,\lambda_c}|^2.
\ee
This agrees with the Fock basis result as $|\alpha_I|^2 =\vev{N_{\rm DM}}$, and like previously discussed, the particle number is defined on an extended space volume which normalizes $|\alpha_{\rm I}|^2$ into an average density. The coherent state's single photon transition rate is also proportional to the dark matter particle number. As a last note in this section, we've treated the single DM patch as a single coherent state for the convenience of calculating the cavity excitation rate, but this largely ignores any decohering feedback on the dark matter state. Decohering perturbations on the patch need a more general density matrix description on the $\{\ket{\alpha(\vec{k}),\vec{k}}\}$ base, which we will leave to another study. Instead, we will consider superposing different DM patches in the following section.

\subsection{Relation to dark matter BEC}
\label{sect:BEC}

The coherent state description is closely related to the usual classical-field treatment of highly occupied axion dark matter. It is therefore useful to clarify its connection with a Bose-Einstein condensation state. Strictly speaking, a particle number conserving condensate and a coherent state are different quantum states. Cosmological axion condensation and its correlation structure have been discussed with different conclusions about the degree of long-range coherence~\cite{Sikivie:2009qn,Guth:2014hsa,Levkov:2018kau}, or concentration toward a common state under astrophysical circumstances~\cite{Kolb:1993zz,Eggemeier:2019jsu,Chan:2022bkz,Wang:2025vhy}. For laboratory conversion, only a normalized macroscopically occupied single-particle mode is assumed. Neglecting the thermally excited part, a condensate with a fixed number of axions occupying the same single-particle mode can be written as
\begin{equation}
|N,\psi\rangle =
\frac{1}{\sqrt{N!}}
\left(\hat{a}_\psi^\dagger\right)^N |0\rangle ,
\end{equation}
whereas a coherent state is a superposition of number eigenstates,
\begin{equation}
|\alpha,\psi\rangle =
e^{-|\alpha|^2/2}
\sum_{n=0}^{\infty}
\frac{\alpha^n}{\sqrt{n!}} |n,\psi\rangle ,
\qquad
\langle N\rangle = |\alpha|^2 .
\end{equation}
The former has a definite particle number and no definite global phase, while the latter has a well-defined phase and Poissonian number fluctuations. However, for large occupation numbers the relative number fluctuation of the coherent state is
\begin{equation}
\frac{\Delta N}{\langle N\rangle}
=
\frac{1}{\sqrt{\langle N\rangle}},
\end{equation}
which becomes negligible due to the high occupation number of the dark matter axions.

For the axion-to-photon conversion process considered here, the relevant matrix element contains one axion annihilation operator. Acting on a number-conserving condensate gives
\begin{equation}
\hat{a}_\psi |N,\psi\rangle
=
\sqrt{N}\, |N-1,\psi\rangle ,
\end{equation}
whereas acting on a coherent state gives
$\hat{a}_\psi |\alpha,\psi\rangle
=
\alpha |\alpha,\psi\rangle .
$
Thus, if the coherent state matches $|\alpha|^2\rightarrow N$, both descriptions give the same leading scaling of the conversion probability,
\begin{equation}
\Gamma_{a\to\gamma} \propto N .
\end{equation}
Although the annihilation operator gives a matrix element proportional to $\sqrt{N}$ for a macroscopically occupied mode, this factor does not represent an additional collective boost. It is the many-body normalization associated with removing one particle from an $N$-particle state, and after squaring the amplitude it gives the usual linear dependence on the occupation number. The back reaction on the condensate is correspondingly suppressed by $1/N$, so the coherent or Bose-Einstein condensation description yields the standard rate proportional to the dark matter density, not an extra $N^2$ enhancement. The difference between the two descriptions lies in the treatment of the global phase and particle-number fluctuations, not in the leading conversion rate.

This observation is important for interpreting the role of coherence in haloscope detection. Bose condensation, or the use of a coherent state to represent a highly occupied mode, provides a convenient classical field limit for axion dark matter.
In the present quantum formulation, the familiar resonant Q dependence is encoded in the detector final-state spectrum, while the dark matter state determines the available occupation and possible phase sensitive correlations.
For the leading single photon conversion rate, a number conserving condensate and a coherent state description are therefore equivalent in the large occupation limit.

\section{Superposed scenarios}
\label{sect:interf}

A major difference between quantum and classical states is that in QM the state can be in a superposition of states. 
While different plane wave $k$ modes tend to decohere due to dispersion, superposition may apply if the DM candidate carries degenerate internal degrees of freedom, like hidden quantum numbers, or internal motion modes inside a DM patch. In such a case, the cavity transition from a superposed DM state can be discussed. A good example is perhaps the dark photon, where there are two dominant transverse polarizations that are practically energy degenerate. Here, we will make some general derivations without going into specific models. 

\subsection{Fock \& internal state superposition}

Consider dark matter that carries a discrete internal index $\xi$ and the dark matter state expands into $\ket{{k}}\rightarrow \ket{{k},\xi}$ 
for each plane wave mode. 
Let's assume this $\xi$ to be degenerate in both the free propagation and the interaction with the cavity's electromagnetic field. For convenience, we also assume the different $\xi$ states are orthogonal to themselves:
\be 
\vev{n_\xi,\xi|n'_{\xi'},\xi'} = \delta_{n_\xi,n'_{\xi'}}\delta_{\xi,\xi'}, ~~{\rm for\ large}~n_\xi,n'_{\xi'},
\label{eq:indepedent_xi}
\ee
so that the canonical operators with each $\xi$ act on their own Fock states independently. The total number of particles in such a superposed state is
\be 
\hat{n}_{\rm tot} \equiv \sum_{\xi} \hat{n}_{\xi} = \sum_{\xi} \hat{a}^\dagger_{\xi}\hat{a}_{\xi}. 
\ee
It is easily checked that for a superposed state $\ket{\psi} = \sum c_{\xi_i} \ket{n_{\xi_i},\xi_i}$, we have $\vev{n_{\rm tot}} =\sum_{\xi_i}|c_{\xi_i}|^2 n_{\xi_i}$, and the cavity excitation is described by the transition process
$ \ket{\psi}\ket{0_{\rm cav}}\rightarrow\ket{\psi'}\ket{1_{\rm cav}}$. To make a more general description of the state, we use the density matrix in terms of the internal $\xi$ and $\xi$-specific number indices, and the density matrix evolution gives
\bea 
\Delta\rho_{m'_{\chi'},\chi';m_{\chi},\chi} = 
\sum_{n_\xi,n'_{\xi'},\xi,\xi'} 
\left( i{\mathbf M} \right)_{m'_{\chi'},\chi';n'_{\xi'},\xi'}~.~ 
\rho_{n'_{\xi'},\xi';n_{\xi},\xi} ~.~
\left( -i{\mathbf M}^* \right)_{n_{\xi},\xi;m_{\chi},\chi}.
\eea
The transition amplitude between the orthogonal base vectors $\{\ket{n_\xi,\xi}\}$ is 
\bea 
{\rm Amp}&\propto&\int {\rm d}\vec{x}{\rm d}t\bra{n'_{\xi'},\xi'}\hat{a}(x) \ket{n_{\xi},\xi}\cdot
\bra{1_{\rm cav}}
\int \frac{{\rm d}\omega_c}{2\pi}
\left(\hat{a}_{\omega_c}e^{-i\omega_c t}\vec{\cal E}_{\omega_c} +\hat{a}^\dagger_{\omega_c}e^{i\omega_c t}\vec{\cal E}_{\omega_c}^* 
\right)
\ket{0} \\
&=&
\int {\rm d}\vec{x}{\rm d}t\left(
\bra{n'_{\xi'},\xi'}
\int \frac{{\rm d}^3 \vec{k}}{(2\pi)^3} \hat{a}_{k} e^{-ikx}
\ket{n_{\xi},\xi}\cdot
\bra{1_{\rm cav}}
\int \frac{{\rm d}\omega_c}{2\pi}
\hat{a}^\dagger_{k_c}e^{i\omega_c t}\vec{\cal E}_{\omega_c}^*
\ket{0}\right) \nonumber \\
&=& \int {\rm d}\vec{x}
\int \frac{{\rm d}\omega_c}{2\pi}~
\vec{\cal E}^*_{\omega_c}\cdot\vec{B}_0~e^{i\vec{k}\cdot\vec{x}}\sqrt{n_{\xi}}~\delta_{n'_{\xi'}-1,n_{\xi}}\delta_{\xi',\xi}\cdot \delta(\omega(\vec{k})-\omega_c) \nonumber
\eea
where cavity excitation lets the dark matter annihilation operator take $n_\xi$ to $n_\xi -1$. Therefore, the transition matrix element
\be 
{\cal M}({n_\xi,\xi\rightarrow}n'_{\xi'},\xi')\propto \sqrt{n_{\xi}}~\delta_{n'_{\xi'}-1,n_{\xi}}\delta_{\xi',\xi}
\label{eq:M_nxi_xi} 
\ee
contains a delta function in {\it both} $n$ and $\xi$ indices. This means each element in $\Delta\rho$ will only receive a contribution from one particular element in $\rho$. Namely,
\be
\Delta\rho =  \left(\sum_{m'_{\chi'},\chi';m_{\chi},\chi} \rho_{m'_{\chi'} +1,\chi';m_\chi+1,\chi}\cdot\sqrt{(m_\chi+1)(m'_{\chi'}+1)}\ket{m'_{\chi'},\chi'}\bra{m_\chi,\chi} \right) \times ...
\label{eq:transferred_matrix} 
\ee
The omitted part is independent of $n_\xi$ and $\xi$, and can be identified with the transition probability from a dark matter $\ket{1}$ state. The total transition probability sums over each measured cavity mode. The DM out state is unmeasured, so $\{n_\xi,\xi\}$ should be partially traced over:
\bea
\Delta\rho_{\rm cav}&=& {\rm Tr}_{\{n_\xi,\xi\}}\Delta\rho \propto 
\sum_{\lambda_c,\lambda'_c}\int\frac{{\rm d}\omega_c {\rm d}\omega'_c}{(2\pi)^2}
\ket{\omega'_c,\lambda'_c} \bra{\omega_c,\lambda_c}
\\
&\cdot&
\sum_{n_{\xi},\xi} \bra{n_\xi,\xi}
\left(
\sum_{m'_{\chi'},\chi';m_{\chi},\chi} \rho_{m'_{\chi'} +1,\chi';m_\chi+1,\chi}\cdot\sqrt{(m_\chi+1)(m'_{\chi'}+1)}\ket{m'_{\chi'},\chi'}\bra{m_\chi,\chi}
\right)
\ket{n_\xi,\xi}
 \nonumber
\eea
If the initial density matrix is a superposed state with elements given by $\{c_{n'_{\xi'},\xi'}c^*_{n_{\xi},\xi}\}$, we have a signal rate linearly dependent on the dark matter number 
\be 
P_{\rm tot} \propto \sum_{n_\xi,\xi} n_\xi |c_{n_\xi,\xi}|^2 =\vev{\hat{n}_{\rm tot}} 
\ee
This shows that when the transition does not differentiate between $\{\xi\}$, a common transition rate is derived for Fock state superpositions as long $\vev{\hat{n}_{\rm tot}}$ remains the same, which is matched to the dark matter number. Technically, the delta functions in Eq.~\ref{eq:M_nxi_xi} are blind to any interference between $\ket{n_\xi,\xi}$, and the transition rate does not differ for a superposed state, or that from a diagonal $\rho_{n_\xi,\xi}$, i.e. a $|c_{n_\xi,\xi}^2|$-weighted mixed state.

\medskip

The situation is qualitatively similar if the DM $\xi$ couple differently with the cavity. For instance, between the polarization of a dark photon and the cavity mode's polarization $\lambda_c$.
In such a case, Eq.~\ref{eq:M_nxi_xi} is modified into
\be 
{\cal M}(n_\xi,\xi;0\rightarrow n'_{\xi'},\xi';1_{\lambda_c})\propto \sqrt{n_{\xi}}~\delta_{n'_{\xi'}-1,n_{\xi}}\delta_{\xi,\xi'}\cdot{\cal M}(\xi',\lambda_c),
\ee
where ${\cal M}(\xi',\lambda_c)$ comes from a polarization-dependent spatial wavefunction integration. The delta functions remain due to Eq.~\ref{eq:indepedent_xi}. The density matrix element in Eq.~\ref{eq:transferred_matrix} is extended with the cavity mode polarization index
\bea
\Delta\rho_{m'_{\chi'},\chi',\lambda'_c;m_{\chi},\chi,\lambda_c} &\propto& [\sqrt{n'_{\xi'}}\delta_{m'_{\chi'}+1,n'_{\xi'}}\delta_{\chi',\xi'}{\cal M}(\xi',\lambda'_c)].(\rho_{n'_{\xi'},\xi';n_{\xi},\xi}).
[\sqrt{n_{\xi}}\delta_{m_{\chi}+1,n_{\xi}}\delta_{\chi,\xi}{\cal M}^*(\xi,\lambda_c)] \nonumber \\
&=& \rho_{m'_{\chi'} +1,\chi';m_\chi+1,\chi}\cdot\sqrt{(m_\chi+1)(m'_{\chi'}+1)}\cdot {\cal M}({\chi'},\lambda'_c) {\cal M}^*({\chi},\lambda_c)
\eea
with repeated indices summed over. Again, the two deltas with $n_\xi, \xi$ forbid any contribution from more than one $\rho$ element. The $\xi$-dependence in the transition probability becomes
\be
P_{\rm tot} \propto {\rm Tr_{\lambda_c} } {\Delta\rho_{\rm cav}} =\sum_{n_\xi,\xi,\lambda_c} n_\xi |c_{n_\xi,\xi}|^2 |{\cal M}(\xi,\lambda_c)|^2,
\label{eq:fock_propto_number}
\ee
which also gives the same transition rate as that from a probabilistic mixture.

\subsection{Superposed coherent states}

The superposition scenario of coherent states can be worked out in a similar manner. Internal degrees of freedom $\xi$ also apply to coherent states in case of a direct product $\ket{\alpha,{k}}\rightarrow \ket{\alpha,{k}}\otimes\ket{\xi}$, which also satisfies an orthogonality condition for $\xi$-specific and {\it distinct} coherent states $\tilde{\alpha}$:
\be 
\vev{\tilde{\alpha},\xi|\tilde{\alpha}',\xi'} \rightarrow \delta_{\tilde{\alpha},\tilde{\alpha}'}\delta_{\xi,\xi'},~~ {\rm for}~|\vev{\tilde{\alpha}|\tilde{\alpha}'}|^2  =  e^{-|\tilde{\alpha}-\tilde{\alpha}'|^2} \rightarrow \delta_{\tilde{\alpha},\tilde{\alpha}'}.
\ee
By `distinct', the tilde sign indicates that such $\{\tilde{\alpha}\}$ are sufficiently distant from each other. One can take dark matter patches to be mutually distinct as their $|\tilde{\alpha}|^2$ are large numbers. Note $\{\tilde{\alpha}\}$ do not form a complete basis, and they should be understood as given values dictated by the DM in-state. $\xi$-tagged coherent states are also independent in $\xi$ as they are generated by ${\xi}$-specific operators. Consider a superposed dark matter with such coherent states:
\be 
\ket{\psi} = \sum_{\tilde{\alpha},\xi} c_{\tilde{\alpha},\xi}\ket{\tilde{\alpha},\xi}.
\ee
The different components may stay in coherence if they manage to maintain spatial overlap, e.g., within their coherent distances. As $|c_{\tilde{\alpha},\xi}|$ can be absorbed into $\tilde{\alpha}$, $c_{\tilde{\alpha},\xi}$ are not uniquely determined in a single superposition; we can still work with $\ket{\tilde{\alpha},\xi}$ states since we expect them to eventually emerge after decoherence.
Since $\ket{\tilde{\alpha},\xi}$ is an eigenstate of $\hat{a}_\xi$, we expect the cavity mode excitation amplitude to satisfy
\be 
{\cal M}(\tilde{\alpha},\xi,0_{\rm cav}\rightarrow \tilde{\alpha}',\xi',1_{\rm cav}) \propto \tilde{\alpha}\cdot  \delta_{\tilde{\alpha},\tilde{\alpha}'}~\delta_{\xi,\xi'} {\cal M}(\xi,\lambda_c).
\label{eq:M_alpha_xi}
\ee
which also contains deltas in both $\tilde{\alpha}$ and $\xi$ indices. This is coherent states' equivalent to Eq.~\ref{eq:M_nxi_xi}, and it is simpler in comparison as being diagonal with $\{\tilde{\alpha}, \xi\}$. $\delta_{\xi,\xi'}$ allows us to add up each $\xi$ component's signal separately. The transition density matrix is derived by a multiplicative factor proportional to $\tilde{\alpha}\tilde{\alpha}'^*$ to each nonzero element of the in-state DM density matrix,
\be 
\Delta \rho \propto \sum_{\tilde{\alpha},\xi;\tilde{\alpha}',\xi'}\rho_{\tilde{\alpha},\xi;\tilde{\alpha}',\xi'} \cdot \tilde{\alpha}\tilde{\alpha}'^* \ket{\tilde{\alpha},\xi}\bra{\tilde{\alpha}',\xi'}.
\ee
and the transition probability is also proportional to the DM particle number:
\be  
P_{\rm tot} \propto {\rm Tr}\Delta\rho = \sum_{\tilde{\alpha}_\xi,\xi} |\tilde{\alpha}_\xi|^2 |c_{\tilde{\alpha}_{\xi},\xi}|^2 =\sum_{\tilde{\alpha}_\xi,\xi}\vev{\tilde{\alpha}_\xi,\xi|\hat{n}|\tilde{\alpha}_\xi,\xi}=\vev{\hat{n}_{\rm tot}}.
\label{eq:coherent_propto_number}
\ee
This agrees well with the Fock-basis result in Eq~\ref{eq:fock_propto_number} which does not assume collective coherence. Note the particle number operator is diagonal with distinct coherent states, i.e. $\vev{\tilde{\alpha}|\hat{n}|\tilde{\alpha}'}=\tilde{\alpha}^*\tilde{\alpha}~\delta_{\tilde{\alpha},\tilde{\alpha}'}$
, Eq.~\ref{eq:coherent_propto_number} is blind to off-diagonal terms in the DM density matrix, and it does not distinguish between a superposition and a mixture of distinct coherent states.

The signal rate's agreement with and without coherence is a result of the interaction Hamiltonian's linear dependence on the axion field operator, and in both cases, of the DM state being normalized to the axion particle number. One would expect genuine interference to occur in the case of a more complicated interaction that brings more than one distinct initial state to contribute to a common final state. Namely, when the transition amplitude ${\cal M}$ isn't a one-to-one map on the DM's basis. Another possibility is an interaction operator to a higher power of the DM field operator, so that the transition rate involves $\vev{\phi}^{n>2}$ and is no longer linear in $\vev{\hat{n}_{\rm DM}}$---this typically involves instantaneous multi-excitations, and can be more suppressed by DM coupling.

\begin{figure}[h]
    \centering
    \includegraphics[width=0.5\linewidth]{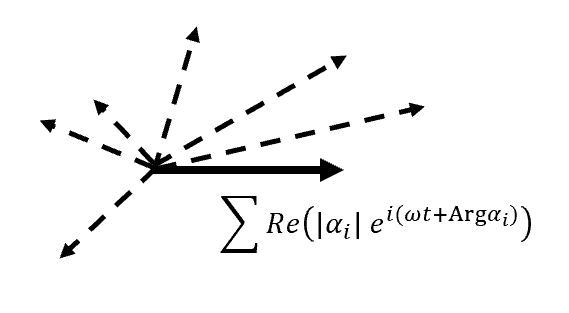}
    \caption{Superposed distinct coherent states have a field vev as the sum of each component's real-axis projection.}
    \label{fig:coherent_vector_sum}
\end{figure}

We can make a few more comments about the coherent states. The particle number is a quantum operator, while a classical treatment uses field amplitude and often models the DM as a single plane wave with an amplitude $A =\sqrt{\eta\rho_{\rm DM} /m_{\rm DM}}$ within its coherence time scale. The normalization coefficient $\eta$ ranges from 1 to 2 following the level of randomness among the classical constituents. For distinct coherent states, the dark matter field operator vev also has classical-wave behavior:
\be 
\bra{\psi}\hat{a}_\xi(\vec{x})\ket{\psi} = {\sum_{\tilde{\alpha},\xi}} |c_{\tilde{\alpha}_{\xi},\xi}|^2 {2} \mathbf{Re}\left(~|\tilde{\alpha}_{\xi}| 
e^{i\omega t -i\vec{k}\cdot\vec{x}+i\mathbf{Arg}{\tilde{\alpha}_{\xi}}}\right)
\label{eq:coherent_field_value_sum}
\ee
The distinct sinusoidal components add up classically, as is illustrated in Fig.~\ref{fig:coherent_vector_sum}. For modes with common $\omega$ and $\vec{k}$, this expression can be rewritten as the field vev from one single coherent state,
\be 
\bra{\tilde{A}}
\hat{a}(\vec{x})
\ket{\tilde{A}}= {2}
\mathbf{Re}\left(|\tilde{A}| 
e^{i\omega t -i\vec{k}\cdot\vec{x}+i\mathbf{Arg}{\tilde{A}}}
\right) 
\equiv
{\sum_{\tilde{\alpha},\xi}}
|c_{\tilde{\alpha}_{\xi},\xi}|^2 {2} \mathbf{Re}\left(~|\tilde{\alpha}_{\xi}| 
e^{i\omega t -i\vec{k}\cdot\vec{x}+i\mathbf{Arg}{\tilde{\alpha}_{\xi}}}\right),
\ee
in the same way as one constructs a classical coherent sum, so obviously it will match $\rho_{\rm DM}$ like classical waves. Here, let's check if $\ket{\tilde{A}}$ also properly normalizes as a quantum state. Its particle number expectation is $\vev{\hat{n}}=|\tilde{A}|^2$, which equals the sum of quadrature $\sum|c_{\tilde{\alpha}_{\xi,i},\xi}\tilde{\alpha}_{\xi,i}|^2$ plus their cross-terms, and matches the classical Hamiltonian density. In the nonrelativistic limit $\omega\approx m_a$, $m_a\bra{\tilde{A}}\hat{n}\ket{\tilde{A}}$ also gives the correct energy density.

\section{Summary and outlook}

To summarize, we have developed a fully quantum treatment of resonant axion to photon conversion in haloscope cavities. In this formulation, the familiar resonant $Q$ dependence is encoded in the spectral density of the metastable cavity photon states.
We take Fock states and coherent states as the two most popular quantum bases, on top of which the dark matter state can be constructed as a superposition. These choices represent the opposite limiting descriptions: number-specific states without a definite global phase, and phase-coherent states with an indefinite particle number. For an incoherent Fock-state ensemble, the total signal is obtained by summing the single-particle conversion probability over the dark-matter occupation number. For a coherent state, the conversion amplitude is proportional to the coherent-state parameter, so that the rate is proportional to the mean particle number. When it comes to the resonant conversion rate in a cavity, both choices are shown explicitly to converge to the same $Q$-factor enhanced rate, in agreement with classical-field results. The classical-like behavior derives from linear dependence of the axion field in the interaction Hamiltonian that yields a one-to-one mapped transition matrix, whose trace is insensitive to superpositions in the dark matter state. We also discussed the BEC description of axion dark matter.  For a BEC state, the conversion amplitude is the same as that of the coherent state in the large $N$ limit. The descriptions therefore give the same conversion rate and reproduce the standard haloscope power formula when normalized to the same local dark-matter density.

These results show that the leading haloscope signal does not rely on global coherence of the dark-matter field. Coherence provides a convenient classical-like description of highly occupied axion dark matter, and the cavity $Q$ enhancement is encoded in the detector final state spectrum in this quantum formulation. 
By leading we refer to the $\ket{0}\rightarrow\ket{1}$ excitation of the cavity mode, for a low excitation rate cavity with a readout drainage where the cavity mostly sits on its ground state. This is typical for a small-size cavity at relatively high frequency. The situation is slightly different if the cavity's excitation rate is large enough to sustain a nonzero occupation number on the resonant mode, or even pumped; recent developments in sophisticated detection schemes also offer interesting new avenues for further study of their response to the dark matter's quantum state. 

\bigskip

{\bf Acknowledgement.}~~

The authors acknowledge support in part by the National Natural Science Foundation of China (grant no. 12447105).

\bibliography{refs1}

\appendix
\section{Halo-cavity spectral matching and the effective quality factor}
\label{app:maxwell_qeff}

\begin{figure*}[!t]
\centering
\includegraphics[width=\textwidth]{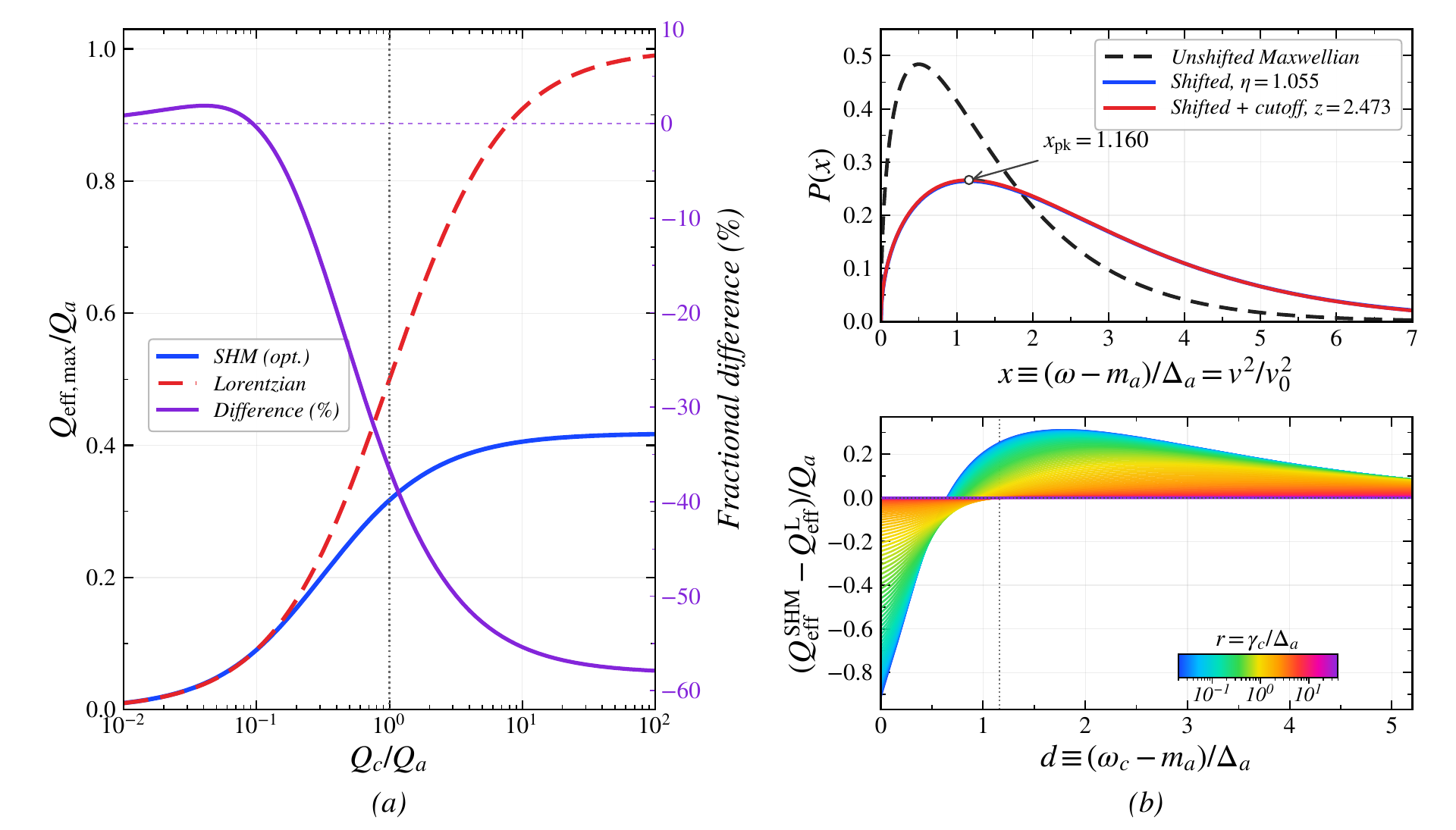}
\caption{
Axion energy spectra and halo-cavity spectral overlap for the SHM
benchmark specified in the text.
\textbf{(a)} Optimized enhancement $Q_{\rm eff,max}/Q_a$ for the
SHM (solid blue) and Lorentzian reference (dashed red), with their
percentage difference
$100(Q_{\rm eff,max}^{\rm SHM}/Q_{\rm eff,max}^{\rm L}-1)$
shown on the right axis (purple).
\textbf{(b)} Upper: normalized energy distributions for the unshifted
Maxwellian (dashed black), laboratory-shifted Maxwellian (blue),
and shifted distribution with the escape cutoff (red).
Lower: detuning-dependent difference
$(Q_{\rm eff}^{\rm SHM}-Q_{\rm eff}^{\rm L})/Q_a$,
color-coded by $r=\gamma_c/\Delta_a$.
}
\label{fig:app_shm_optimized}
\end{figure*}

The momentum average in Eq.~\ref{eq:rate_canonical} depends on the axion energy distribution sampled by the laboratory cavity. For a laboratory with a relative velocity to the virialized halo, the dark matter velocity in the halo is $\vec u=\vec v+\vec v_{\rm lab}(t)$, where $\vec v$ is the laboratory axion velocity and $\vec v_{\rm lab}=\vec v_\odot+\vec v_\oplus(t)$. We take
\begin{equation}
P_{\rm G}(\vec u)=\frac{e^{-u^2/v_0^2}\Theta(v_{\rm esc}-u)}{\pi^{3/2}v_0^3N_{\rm esc}},\quad
N_{\rm esc}=\operatorname{erf}(z)-\frac{2z}{\sqrt\pi}e^{-z^2},
\label{eq:app_truncated_galactic}
\end{equation}
with $v_0=\sqrt2\,\sigma_v$, $z=v_{\rm esc}/v_0$ and $\sigma_v$ the one-dimensional velocity dispersion. The nonrelativistic energy $\omega=m_a+m_av^2/2$ defines
\begin{equation}
\Delta_a\equiv\frac{m_av_0^2}{2},\quad
x\equiv\frac{\omega-m_a}{\Delta_a}=\frac{v^2}{v_0^2},\quad
\eta(t)\equiv\frac{v_{\rm lab}(t)}{v_0},\quad
Q_a\equiv\frac{m_a}{\Delta_a}.
\label{eq:app_shifted_dimensionless}
\end{equation}
Angular averaging of the (nonrelativistic) boosted distribution gives the normalized laboratory energy density $\mathcal P_{\eta,z}(x)=\Delta_a f_a^{\rm lab}(m_a+\Delta_a x)$, for $0<\eta<z$,
\begin{equation}
\mathcal P_{\eta,z}(x)=\frac{1}{2N_{\rm esc}\sqrt\pi\,\eta}
\begin{cases}
e^{-(\sqrt x-\eta)^2}-e^{-(\sqrt x+\eta)^2},&0\leq\sqrt x<z-\eta,\\
e^{-(\sqrt x-\eta)^2}-e^{-z^2},&z-\eta\leq\sqrt x<z+\eta,\\
0,&\text{otherwise}.
\end{cases}
\label{eq:app_truncated_energy}
\end{equation}
Without the escape cutoff this becomes $\mathcal P_\eta(x)=e^{-x-\eta^2}\sinh(2\eta\sqrt{x})/(\sqrt\pi\eta)$ for $x\geq0$, and its unshifted limit is $\mathcal P_0(x)=2\sqrt{x}e^{-x}/\sqrt\pi$. The boost moves the energy maximum from $x_{\rm pk}=1/2$ to the positive root of $\sqrt{x_{\rm pk}}=\eta\coth(2\eta\sqrt{x_{\rm pk}})$ and broadens the spectrum as illustrated in the upper plot of Fig.~\ref{fig:app_shm_optimized}(b). This energy distribution is appropriate when the momentum dependence in the overlap $|\mathcal F_{\vec k,\lambda_F}|^2$ in Eq.~\ref{eq:rate_canonical} is small; otherwise a momentum-dependent integral is required. Annual modulation in $\eta(t)$ may slightly shift the spectral peak and the preferred cavity tuning.

For the cavity-readout system we take a normalized Lorentzian $f_{\rm cav}(\omega)=\gamma_c/\{\pi[(\omega-\omega_c)^2+\gamma_c^2]\}$, with $\gamma_c=\omega_c/(2Q_c)$, and define the detuning $d=(\omega_c-m_a)/\Delta_a$ and the width ratio $r=\gamma_c/\Delta_a=(Q_a/2Q_c)(\omega_c/m_a)$. The finite-linewidth replacement for the $Q_c$ enhancement is
\begin{equation}
\frac{Q_{\rm eff}^{\rm SHM}}{Q_a}
=\frac12\int_0^{(z+\eta)^2}\!dx\,\mathcal P_{\eta,z}(x)
\frac{r}{(x-d)^2+r^2},\ \ ~{\rm with}~
Q_{\rm eff}=\frac{\pi m_a}{2}\int d\omega\,f_a^{\rm lab}f_{\rm cav}.
\label{eq:app_Qeff_truncated}
\end{equation}
Thus $P_{\rm cav}=|g_{a\gamma}|^2B_0^2V_cC\,\rho_{\rm DM}Q_{\rm eff}/m_a$ at the leading order. The overlap separates the incoming halo probability from the cavity selectivity: changing $d$ shifts the detector through the energy line, while decreasing $r$ narrows its acceptance. Positive detuning ($d>0$) therefore describes tuning to axion kinetic energy above $m_a$, not a loss of resonance.

Two limits explain the behavior of the detuning and linewidth scans. For $r\gg1$ at $d=\mathcal O(1)$, the cavity samples the entire normalized halo distribution. Writing $\mu_x\equiv\langle x\rangle$ and $\sigma_x^2\equiv\langle(x-\mu_x)^2\rangle$ for moments of $\mathcal P_{\eta,z}$,
\begin{equation}
\frac{Q_{\rm eff}}{Q_a}=\frac{1}{2r}\left[1-\frac{\sigma_x^2+(\mu_x-d)^2}{r^2}+\mathcal O(r^{-4})\right],\quad
Q_{\rm eff}\simeq Q_c.
\label{eq:app_Qeff_broad_limit}
\end{equation}
The leading signal is insensitive to halo shape; the first spectral correction favors $d\simeq\mu_x$ when the cavity is sufficiently broad ($\mu_x=2.574$ for the benchmark below). In the opposite limit $r\to0$,
\begin{equation}
Q_{\rm eff}\longrightarrow\frac{\pi Q_a}{2}\mathcal P_{\eta,z}(d),\qquad d_{\rm opt}\longrightarrow x_{\rm pk}.
\label{eq:app_Qeff_narrow_shifted}
\end{equation}
The high-$Q_c$ signal consequently saturates at the local spectral peak rather than growing without bound. At intermediate widths, $d_{\rm opt}$ instead maximizes the convolution, so it need not coincide with $x_{\rm pk}$. In particular, nominal equality $Q_a=Q_c\equiv Q$ means $r\simeq1/2$, rather than equality of the physical halo and cavity full widths:
\begin{equation}
\left.\frac{Q_{\rm eff}}{Q}\right|_{Q_a=Q_c}
=\frac14\int\!dx\,\frac{\mathcal P_{\eta,z}(x)}{(x-d)^2+1/4}.
\label{eq:app_Qeff_equalQ}
\end{equation}
For a `Standard Halo Model' (SHM) of the Milky Way, $(v_0,v_{\rm lab},v_{\rm esc})=(220,232,544)\,{\rm km\,s^{-1}}$, we have $\eta=1.055$, $z=2.473$, $Q_a=3.71\times10^6$, $x_{\rm pk}=1.160$ and $\Delta x_{\rm FWHM}=3.440$ For this benchmark, $x_{\rm pk}<(z-\eta)^2$, so the escape cutoff changes the normalization near the spectral maximum but leaves its position unchanged. Thus $Q_{a,{\rm FWHM}}=Q_a/3.440=0.291Q_a$: the nominal scale $Q_a=m_a/\Delta_a$ must not be mistaken for an FWHM-defined quality factor. At $Q_a=Q_c$, optimization gives $d_{\rm opt}=1.451$ and $Q_{\rm eff,max}^{\rm SHM}=0.317Q$, compared with $d_{\rm opt}=0.807$ and $0.462Q$ in the unshifted Maxwellian. The escape cutoff changes the shifted result from $0.315Q$ to $0.317Q$; the laboratory boost dominates the difference.

For the symmetric Lorentzian axion reference with full width $\Delta_a$, the corresponding overlap is
\begin{equation}
\frac{Q_{\rm eff}^{\rm L}}{Q_a}=
\frac{1+2r}{4d^2+(1+2r)^2}.
\label{eq:app_lorentzian_reference}
\end{equation}
Its maximum occurs at $d=0$, whereas the SHM detuning curves peak above threshold. At $Q_a=Q_c$, $Q_{\rm eff,max}^{\rm L}=0.500Q$, so the shifted SHM peak is $36.6\%$ smaller under this stated linewidth convention. The optimized responses in Fig.~\ref{fig:app_shm_optimized}(a) approach one another for broad cavities and differ increasingly as spectral resolution improves; their relative difference crosses zero near $Q_c/Q_a=0.0934$. In the narrow-cavity limit, Eqs.~\ref{eq:app_Qeff_narrow_shifted} and \ref{eq:app_lorentzian_reference} give $Q_{\rm eff,max}^{\rm SHM}/Q_a\to0.418$ and $Q_{\rm eff,max}^{\rm L}/Q_a\to1$, respectively. The lower plot of Fig.~\ref{fig:app_shm_optimized}(b) shows the difference between the SHM and Lorentzian responses at fixed detuning for a range of cavity widths, using $r\simeq Q_a/(2Q_c)$. For narrow cavities, the negative difference near $d=0$ reflects the suppression of the SHM spectrum at the rest-mass threshold, where the Lorentzian spectrum is maximal. At selected positive detunings the SHM response exceeds the Lorentzian despite its smaller optimized peak, distinguishing the best attainable signal from the response at a prescribed tuning. The reference Lorentzian is symmetric about $m_a$ and extends below the kinetic threshold, so the quoted percentage characterizes the stated line-shape convention, not a comparison at equal physical FWHM. These spectral effects modify the rate in Eq.~\ref{eq:rate_canonical} through its energy weighting, without altering its quantum-state occupation dependence.

\end{document}